\documentclass[twocolumn]{aastex701}

\usepackage{xcolor}

\providecommand{\correspondingauthor}[1]{}
\providecommand{\uat}[2]{#1~(#2)}

\shorttitle{Ultrafast Rotators and the Loeb Barrier}
\shortauthors{Eldadi and Loeb}

\begin{document}

\title{A Search of Rubin Observatory Data for Ultrafast Rotators That Violate the Loeb Barrier}

\correspondingauthor{Omer Eldadi}

\author{Omer Eldadi}
\affiliation{Astronomy Department, Harvard University, 60 Garden St., Cambridge, MA 02138, USA}
\email[show]{omer.eldadi@cfa.harvard.edu}

\author{Abraham Loeb}
\affiliation{Astronomy Department, Harvard University, 60 Garden St., Cambridge, MA 02138, USA}
\email{aloeb@cfa.harvard.edu}

\begin{abstract}
Rubin data reveal candidate kilometer-sized asteroids rotating in minutes. \citet{Loeb2026Barrier} took iron strength as the ceiling on the tension-limited spin of natural bodies \citep{Hirabayashi2015,Pan2025} and named it the Loeb Barrier. An elastic sphere of diameter $D$ and rotation period $P$ crosses the barrier when $D/(0.69~{\rm km})>P/(1~{\rm min})$ for rock with flaws shorter than 0.64~m (weak barrier; 1~MPa, 2000~kg~m$^{-3}$) and $D/(6.96~{\rm km})>P/(1~{\rm min})$ for iron (strong barrier; 400~MPa, 7800~kg~m$^{-3}$). Rubin's 30~s exposures keep half a double-peaked amplitude only above 1.14~km (weak barrier) and 11.54~km (strong). Within 4.6~Gyr, Yarkovsky-O'Keefe-Radzievskii-Paddack (YORP) spin-up brings rocky bodies at 2.5~au to the weak barrier only below $D=4.68$ to 12.06~km and iron bodies to the strong one below 0.29~km. No known 1 to 20~km rotator clearly crosses either barrier: as a dark sphere, (491384) 2012 BZ145 needs 0.77~MPa, and 2025 MN45 needs 1.16~MPa if as elongated as its light curve implies. If its 4.18~min period holds, 491384 needs a surface tougher than chondrites or a weak shell over a tougher core. Searches of 19,398 asteroids in Rubin Data Preview~2 (DP2), 22,451 in its prompt-pipeline photometry and 1652 in the live survey recovered six published fast rotators; no candidate violator survived vetting. DP2 completeness is 7.59\% to 15.26\% on the weak barrier and at most 1.92\% on the strong. A confirmed strong-barrier violator larger than a few kilometers would need a higher strength-to-density ratio than iron and a spin-up path other than YORP.
\end{abstract}

\keywords{\uat{Asteroid rotation}{2211}; \uat{Asteroids}{72}; \uat{Light curves}{918}; \uat{Main belt asteroids}{2036}; \uat{Sky surveys}{1464}}

\section{Introduction} \label{sec:intro}

Asteroids larger than 0.15 to 0.20~km rarely rotate faster than once per 2.2~h, a barrier that holds up to about 10~km and marks the spin limit of gravity-bound rubble piles \citep{PravecHarris2000,Holsapple2001,PravecHarrisWarner2006}. Faster rotators of this size, such as 2001 OE84 \citep{Pravec2002OE84,Polishook2017} and the 25 super-fast rotators with $D=0.43$ to 7.87~km found by the Zwicky Transient Facility \citep[][see also \citealt{Chang2014,Chang2017,Chang2019}]{Chang2022}, need cohesion, for example from van der Waals forces \citep{SanchezScheeres2014,Rozitis2014}, or a coherent interior. Because strength falls with size, it cannot raise the spin limit of bodies larger than a few kilometers \citep[][see also \citealt{PravecHarrisWarner2006}]{Holsapple2007}.

\citet{Vavilov2026} list 66 candidate super-fast rotators in Rubin Data Preview~2 (DP2) and other Rubin photometry, including (491384) 2012 BZ145, with $D=2.53$~km for the median albedo of C types and $P=4.18$~min, and 2025 MN45, with $D=1.07$~km and $P=1.86$~min \citep[1.88~min in][]{Greenstreet2026}.

Tension at the center of a spinning coherent body sets the spin at which it fails \citep{Hirabayashi2015,Pan2025}; for a fixed strength this limit is a line of constant equatorial speed, the strength-regime spin limit of \citet{Holsapple2007}. \citet{Loeb2026Barrier} took the strength of iron as the ceiling of this second barrier for natural bodies and named it the Loeb Barrier: a 7~km body that rotates in less than a minute would carry more stress than iron meteorites can bear. How fast can a coherent body rotate? Can a known natural process bring a kilometer-sized body past that limit within 4.6~Gyr? And can the Legacy Survey of Space and Time \citep[LSST;][]{Ivezic2019}, with its 30~s exposures, detect a body beyond it? We answer these questions and search Rubin photometry, from DP2 and from the Prompt Products Database of the live survey, for rotation periods down to 20~s, below the 86.40~s limit of \citet{Vavilov2026}.

\section{The Loeb Barrier} \label{sec:barrier}

Consider a homogeneous, isotropic, linear-elastic sphere of radius $R=D/2$ and density $\rho$, unstressed before spin-up, that rotates at angular speed $\omega$. Its largest tensile stress acts at the center, where the equatorial plane is in equal biaxial tension \citep{Chree1895,Dobrovolskis1982,Davidsson1999,Hirabayashi2015,Pan2025}:
\begin{equation}
\sigma_c=k\,\rho\,\omega^2R^2,\qquad k(\nu)=\frac{12+\nu-5\nu^2}{5(1-\nu)(7+5\nu)},
\label{eq:stress}
\end{equation}
where $\nu$ is Poisson's ratio. For $\nu=0.25$, $k=191/495$, and the hoop stress at the equatorial surface, $(94/495)\,\rho\omega^2R^2$, is 0.49 of the central value. The coefficient 0.4 of \citet{Loeb2026Barrier} exceeds $k$ by 3.66\% at $\nu=0.25$.

With the equatorial speed $v=\omega R=\pi D/P$, a body of tensile strength $S$ fails when $v$ exceeds
\begin{equation}
v_c=\left(\frac{S}{k\rho}\right)^{1/2},
\label{eq:vc}
\end{equation}
so the barrier is a line of constant equatorial speed, crossed when
\begin{equation}
\frac{D}{X}>\frac{P}{1~{\rm min}},\qquad X=\frac{(60~{\rm s})\,v_c}{\pi}.
\label{eq:barrier}
\end{equation}

The weak barrier takes $S=1$~MPa and $\rho=2000$~kg~m$^{-3}$, so $v_c=36.00$~m~s$^{-1}$ and $X=0.69$~km. A crack of length $2\ell$ limits the strength to $\sigma_f=K_{IC}/(\pi\ell)^{1/2}$ \citep{Griffith1921}, and chondrites have $K_{IC}=0.62\pm0.12$~MPa~m$^{1/2}$ (Chelyabinsk) to about 2~MPa~m$^{1/2}$ \citep{MoyanoCambero2017}; for $K_{IC}=1$~MPa~m$^{1/2}$ a 1~m flaw allows 0.80~MPa and a 100~m flaw 0.08~MPa. Centimeter samples of ordinary chondrites hold $23\pm13$~MPa in tension \citep{Flynn2018}, but larger targets are weaker \citep{HousenHolsapple1999}, and carbonaceous chondrites about ten times weaker \citep{PohlBritt2020}. Impacts crack an old kilometer-sized body on scales of 100~m or more (Section~\ref{sec:known}), so it should hold about 0.1~MPa or less. The weak barrier sits ten times higher and needs flaws shorter than 0.64~m, a generous ceiling for fractured rock; a barrier at 0.1~MPa would be crossed by six Rubin candidates (Table~\ref{tab:rotators}).

The strong barrier takes $S=400$~MPa, which \citet{Borovicka2026} give as the tensile and compressive strength that iron meteorites can reach, and $\rho=7800$~kg~m$^{-3}$, close to their bulk density of $7500\pm200$~kg~m$^{-3}$, so $v_c=364.56$~m~s$^{-1}$ and $X=6.96$~km (6.85 to 6.88~km for $\nu=0.29$ to 0.30, closer to iron). Laboratory samples of iron meteorites reach 335 to 411~MPa \citep{OstrowskiBryson2019,Ueki2021}. Because strength falls with size \citep{Holsapple2007}, 400~MPa is a ceiling for a kilometer-sized iron body. On the strong barrier a 7~km body must rotate in 60.32~s, and a 2~min period needs $D=13.93$~km.

Self-gravity lowers the central tension by the fraction $0.95\,\Gamma$ \citep{Hirabayashi2015}, with $\Gamma=(4/3)\pi G\rho R^2/v^2$: by at most 4.10\% on the weak barrier for $D\leq20$~km and at most 0.97\% on the strong barrier up to 50~km, so we neglect it. Elongation raises the central tension (by a factor of 1.66 for 2025 MN45; Section~\ref{sec:known}), so the barrier lines, drawn for spheres, overstate the spin an elongated body can hold.

\section{Limits of Natural Spin-up} \label{sec:spinup}

\begin{figure*}[t]
\centering
\includegraphics[width=\textwidth]{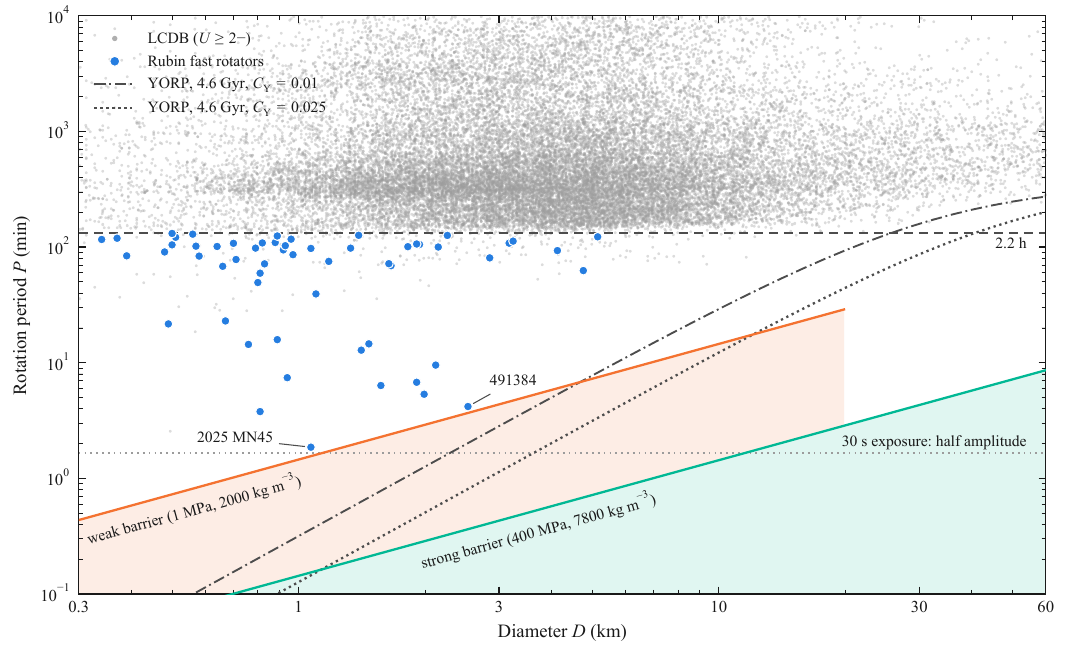}
\caption{Rotation period vs.\ diameter. Gray points: reliable periods from the Asteroid Lightcurve Database \citep[LCDB; quality $U\geq2{-}$, period limits excluded;][updated 2023 October~1]{Warner2009}. Blue circles: 57 of the 66 Rubin fast-rotator candidates of \citet[][Table~4]{Vavilov2026}, with 491384 and 2025 MN45 labeled; nine smaller than 0.3~km lie outside the axes. Orange line: weak barrier, $P=(1~{\rm min})\,D/(0.69~{\rm km})$, drawn up to $D=20$~km, beyond which self-gravity lowers the central tension by more than 4.10\%. Aqua line: strong barrier, $P=(1~{\rm min})\,D/(6.96~{\rm km})$. Shading: beyond the weak barrier only (light orange) or beyond both (light aqua). Dark gray dash-dotted and dotted curves: fastest spin reached by a constant YORP torque within 4.6~Gyr from $P=6$~h for $C_{\rm Y}=0.01$ and 0.025 ($\rho=2000$~kg~m$^{-3}$, $a=2.5$~au, $e=0$). Dashed line: the 2.2~h spin barrier. Dotted horizontal line: $P=1.66$~min, where 30~s exposures halve a double-peaked amplitude. Figure prepared with the help of Claude (Anthropic).}
\label{fig:dp}
\end{figure*}

For a constant Yarkovsky-O'Keefe-Radzievskii-Paddack (YORP) torque on a sphere \citep[][Eq.~1]{Jacobson2014}, the time to reach equatorial speed $v$ from slow rotation is
\begin{equation}
t=\frac{\pi\rho a^2(1-e^2)^{1/2}\,v\,D}{C_{\rm Y} F},
\label{eq:yorp}
\end{equation}
where $a$ and $e$ are the orbital semimajor axis and eccentricity, $C_{\rm Y}$ is the YORP coefficient and $F=10^{14}$~kg~km~s$^{-2}$. At $a=2.5$~au, $e=0$ and $\rho=2000$~kg~m$^{-3}$, the time to the weak barrier grows by 1.00~Gyr per kilometer for $C_{\rm Y}=0.01$. From $P=6$~h, YORP brings a rocky body to the weak barrier within 4.6~Gyr (Figure~\ref{fig:dp}) only if $D<4.68$~km for $C_{\rm Y}=0.01$, or $D<12.06$~km for $C_{\rm Y}=0.025$, the largest of 12 measured coefficients \citep{Durech2024}.

Even with $C_{\rm Y}=0.025$, YORP brings an iron body to the strong barrier within 4.6~Gyr only if $D<0.29$~km, and a 7~km iron body needs about 110~Gyr, or $2.8\times10^{11}$~yr for $C_{\rm Y}=0.01$. These times are lower limits, since the torque is held constant and optimally aligned. A single crater 0.6 mean radii across can reverse the torque at some obliquities \citep{Statler2009}.

An impactor that hits the limb at speed $v_{\rm imp}$, transfers all its momentum and stays below the angle-averaged catastrophic disruption threshold $Q^*_D$ adds at most
\begin{equation}
\frac{\Delta L}{L_b}<\frac{5\,Q^*_D}{v_{\rm imp}\,v_c}
\label{eq:dL}
\end{equation}
of the barrier angular momentum $L_b=(2/5)MRv_c$. With the basalt $Q^*_D$ at 5~km~s$^{-1}$ \citep{BenzAsphaug1999}, evaluated at the density of the body, and $v_{\rm imp}=5.3$~km~s$^{-1}$, this is 2.58\% at $D=2.5$~km and 9.32\% at 7~km for the weak barrier; grazing impacts, with a higher threshold but partial momentum transfer, could exceed it. For a 7~km iron body on the strong barrier the basalt $Q^*_D$ gives 3.52\%, so a single impact would need a $Q^*_D$ 28 times larger, and we know of no measured $Q^*_D$ for iron targets. For many impacts we adopt an intrinsic collision probability of $2.9\times10^{-18}$~km$^{-2}$~yr$^{-1}$ \citep{FarinellaDavis1992,Bottke1994}, $1.4\times10^6$ main-belt bodies larger than 1~km ($1.36\times10^6$ in \citealt{Bottke2005}) and, extrapolated, $10^7$ larger than 200~m, a cumulative slope of $-2.5$ below 200~m \citep{Farinella1998}, and Maxwellian impact speeds with a mean of 5.3~km~s$^{-1}$. In 20,000 Monte Carlo histories over 4.6~Gyr, with limb impacts, full momentum transfer and a single speed of 5.3~km~s$^{-1}$, the 99.9th percentile of the accumulated angular momentum is 7.09\% ($D=2.5$~km) and 16.33\% ($D=7$~km) of the weak-barrier value, and no history reaches the barrier. Maxwellian speeds give 16.94\% at 7~km, or 26.47\% with $Q^*_D$ frozen at its 5~km~s$^{-1}$ value; in that case one history crosses the barrier after a slow impact by a body about 2~km across. Equation~(\ref{eq:dL}) grows with size, to 19.11\% at 12~km, so these percentiles hold only for the sizes simulated.

Laboratory impacts set fragments spinning \citep{FujiwaraTsukamoto1981,Giblin1998}, but fragment spin data are sparse \citep[][Section~3.4]{Holsapple2022}. Collisional birth remains open for the weak barrier; the strong barrier needs 729.12~m~s$^{-1}$ across the body, while the largest remnants reach about 100~m~s$^{-1}$ only after impactors at least half the size of the parent \citep{BenzAsphaug1999}, although no published measurement excludes higher speeds.

\section{Known Rotators and the Case of 491384} \label{sec:known}

In the Asteroid Lightcurve Database \citep[LCDB;][updated 2023 October~1]{Warner2009}, none of the 25,906 reliable entries (quality $U\geq2{-}$) with $1<D\leq20$~km lies beyond either barrier (Figure~\ref{fig:dp}). The closest, (17132) 1999 JV80 ($D=11.58$~km, $P=1.40$~h), rotates 5.00 times more slowly than the weak barrier allows, and 15 of the 16 main-belt periods below 2.2~h for $D>7$~km, including the fastest (Table~\ref{tab:rotators}), are unconfirmed survey values.

None of the 66 Rubin fast-rotator candidates of \citet{Vavilov2026} reaches 1~MPa as an equivalent sphere of 2000~kg~m$^{-3}$ (Table~\ref{tab:rotators}). Nearest are 491384 (0.77~MPa) and 2025 MN45 (0.70~MPa), both for dark albedos; at the 0.71~km diameter of \citet{Greenstreet2026}, 2025 MN45 needs 0.31~MPa. At $D=1.07$~km, as a prolate spheroid \citep{Chree1895,Pan2025}, it needs 0.95~MPa with its light-curve axis ratio of 1.32, a lower bound on the elongation, and 1.16~MPa with the ratio of 1.60 corrected for smearing. At its adopted period 491384 has a single-peaked light curve (Table~\ref{tab:dp2}), whose amplitude does not measure elongation; over its diameter range of 2.11 to 2.85~km it needs 0.54 to 0.98~MPa as a sphere. Both approach the weak barrier only if dark, and 2025 MN45 crosses it only if it is also elongated.

The Rubin colors of 491384 suggest a C type \citep[probability 0.97;][]{Vavilov2026}, and no spectrum exists. Its period is not settled. Our single sinusoid peaks at 249.7~s; \citet{Vavilov2026} double every first-order period, which gives 8.36~min for 491384, and adopt 4.18~min from higher-order fits, so a double-peaked light curve with $P=8.36$~min (central stress 0.19~MPa) is not excluded. At the adopted period, as a sphere, 491384 needs 0.77~MPa at its center, 7.74 times the 0.1~MPa expected for an old fractured body, and Griffith's criterion with $K_{IC}=1$~MPa~m$^{1/2}$ forbids through cracks longer than 1.06~m at the center and 4.38~m at the equatorial surface.

\begin{figure}[t]
\centering
\includegraphics[width=\columnwidth]{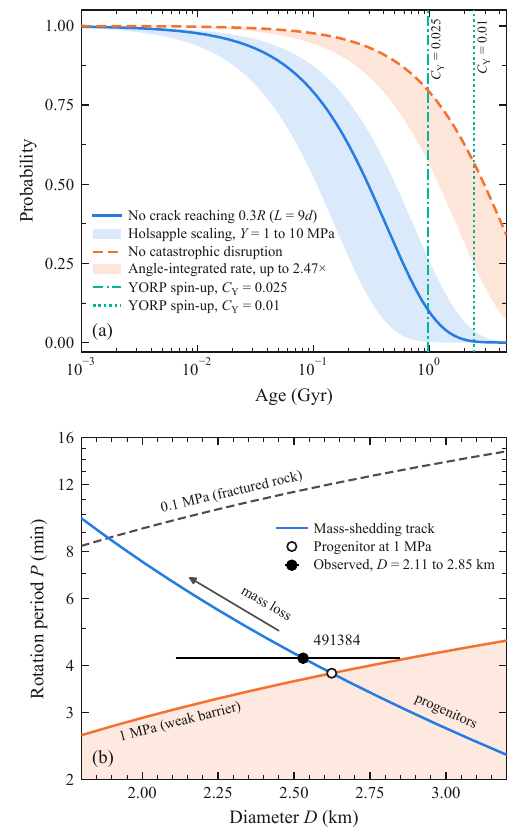}
\caption{The fast rotator (491384) 2012 BZ145. (a) Probability of avoiding each event vs.\ age. Blue: no crack reaching $0.3R$ ($L=9d$), with a band for the crater scaling of \citet{Holsapple2022IMPACTS} at $Y=1$ to 10~MPa. Orange: no catastrophic disruption (basalt $Q^*_D$ of \citealt{BenzAsphaug1999}, Maxwellian speeds with a mean of 5.3~km~s$^{-1}$), with a band for impact-angle-integrated rates up to 2.47 times larger. Aqua lines: constant-torque YORP spin-up from 6~h to the observed period. (b) Rotation period vs.\ diameter for $\rho=2000$~kg~m$^{-3}$. Orange line: central stress of 1~MPa (weak barrier), with higher stresses shaded; gray dashed line: 0.1~MPa. Blue line: torque-free equatorial mass-shedding track, $P=P_{\rm obs}(D/D_{\rm obs})^{-5/2}$. Error bar: diameter range of \citet{Vavilov2026}. Figure prepared with the help of Claude (Anthropic).}
\label{fig:491384}
\end{figure}

With the impact model of Section~\ref{sec:spinup}, we let fractures from an impactor of diameter $d$ reach one crater diameter, $L=9d$, which matches the hard-rock crater scaling of \citet{Holsapple2022IMPACTS} for a crater strength of 4.49~MPa at 5~km~s$^{-1}$. Cracks reaching a depth of $0.3R$, where the hoop tension is 0.75 of its central value, need $d\geq42.17$~m and arrive every 0.43~Gyr, so an interior free of them has even odds only below an age of 0.29~Gyr (0.11 to 1.03~Gyr for crater strengths of 1 to 10~MPa and depths of $0.2R$ to $0.5R$). No age keeps the surface free of critical cracks: impactors larger than 0.49~m arrive every 6.30~kyr (0.63~kyr for edge cracks). At least one catastrophic disruption in 4.6~Gyr has a probability of 0.66 to 0.93 (Figure~\ref{fig:491384}a), so an old body of this size has probably been disrupted.

At the orbit of 491384 ($a=2.62$~au, $e=0.019$), YORP spin-up from 6~h takes 2.42~Gyr for $C_{\rm Y}=0.01$ and 0.97~Gyr for $C_{\rm Y}=0.025$; finishing within 0.3~Gyr would need $C_{\rm Y}=0.08$, 4.04 times the largest measured $C_{\rm Y}/\rho$. The probability that YORP brings 491384 to its spin before the first deep crack is 0.61\% for the 12 measured coefficients (at most 3.18\% over the crack rates of the 1 to 10~MPa scaling) and reaches about 21\% for the theoretical distributions of \citet{Marzari2020}.

Could 491384 have shed a cracked outer layer? Mass leaving the equator carries 2.50 times the mean specific angular momentum, so shedding moves a body along $P=P_{\rm obs}(D/D_{\rm obs})^{-5/2}$ toward smaller $D$ and longer $P$ (Figure~\ref{fig:491384}b): any progenitor was larger, faster and more stressed. The observed $D$ and $P$ set a lower limit on the present strength of 491384: 0.77~MPa at the center and 0.38~MPa at the equatorial surface. Because tension rises inward, a critical surface crack in a body of uniform toughness runs inward and splits it; peeling needs a weak, cracked shell over a tougher core \citep{Hirabayashi2015}.

A young age protects only the interior of 491384. At the adopted period it therefore needs a surface tougher than fractured chondrite, with $K_{IC}\geq4.33$~MPa~m$^{1/2}$ (2.75 to 6.85 for other crack geometries) for a 90\% chance that no impact crack within 1~Myr exceeds the tolerance, or a weak, shedding shell over a tougher core. A smaller diameter would relax all of these, since at fixed absolute magnitude $\sigma_c\propto D^2\propto1/p_V$. Its period and size would decide among these options; its best opposition comes in 2027 October ($V=20.72$).

\begin{deluxetable*}{lcccccc}
\tablecaption{Central Stress of Selected Fast Rotators\label{tab:rotators}}
\tablehead{
\colhead{Object} & \colhead{$D$} & \colhead{$P$} & \colhead{$v_{\rm eq}$} & \colhead{$\sigma_c$} & \colhead{$P/P_{\rm weak}$} & \colhead{$r$ (30~s)} \\
\colhead{} & \colhead{(km)} & \colhead{(s)} & \colhead{(m~s$^{-1}$)} & \colhead{(MPa)} & \colhead{} & \colhead{}
}
\startdata
(491384) 2012 BZ145 & 2.53 & 250.92 & 31.68 & 0.77 & 1.14 & 0.98 \\
(491384), twice the period & 2.53 & 501.84 & 15.84 & 0.19 & 2.27 & 0.98 \\
2025 MN45 & 1.07 & 111.60 & 30.12 & 0.70 & 1.20 & 0.59 \\
(566130) 2017 OY62 & 1.99 & 320.36 & 19.51 & 0.29 & 1.84 & 0.94 \\
(676624) 2016 LC4 & 1.91 & 406.53 & 14.76 & 0.17 & 2.44 & 0.96 \\
(158412) 2002 AN51 & 1.57 & 381.24 & 12.94 & 0.13 & 2.78 & 0.96 \\
(240070) 2001 YS22 & 2.12 & 572.40 & 11.64 & 0.10 & 3.09 & 0.98 \\
(17132) 1999 JV80 & 11.58 & 5048.60 & 7.21 & 0.04 & 5.00 & 1.00 \\
(49639) 1999 JJ17 & 9.32 & 4357.37 & 6.72 & 0.03 & 5.36 & 1.00 \\
\enddata
\tablecomments{Central stress $\sigma_c$ from Equation~(\ref{eq:stress}) for an equivalent sphere with $\rho=2000$~kg~m$^{-3}$ and $k=191/495$ ($\nu=0.25$); $v_{\rm eq}=\pi D/P$. $P_{\rm weak}=\pi D/v_c$ is the weak-barrier period at the same $D$ ($v_c=36.00$~m~s$^{-1}$), and $r$ is the fraction of the dominant light-curve amplitude kept by a 30~s exposure, from Equation~(\ref{eq:smear}): $r_2$ for a double-peaked light curve, but $r_1$ for 491384 at its adopted period, where the dominant term has the rotation period. The first seven rows are the Rubin fast-rotator candidates with $\sigma_c\geq0.10$~MPa, with 491384 listed at its adopted period and at twice that period, since its period is not settled (Section~\ref{sec:known}); with $D$ from \citet[][Table~4]{Vavilov2026} and $P$ from their Section~3.1.1 where it gives more digits, otherwise from their Table~4, which rounds periods to 0.001~h (3.60~s). Their $D$ assumes the median albedo of the color class, rounded to 0.05 for C types in their Table~4, and 0.22 for the S type (158412). For 2025 MN45 the period of 1.88~min given by \citet{Greenstreet2026} gives $\sigma_c=0.69$~MPa, and their diameter of 0.71~km gives 0.31~MPa. For 491384, $\rho=1500$ and 2500~kg~m$^{-3}$ give $\sigma_c=0.58$ and 0.97~MPa. The published cohesions, about 2.3~MPa for 491384 \citep{Vavilov2026} and about 9~MPa for 2025 MN45 \citep{Greenstreet2026}, come from Drucker-Prager criteria and are not peak tensile stresses. The last two rows are the LCDB entry closest to the weak barrier, (17132), and the fastest main-belt rotator larger than 7~km, (49639) \citep[][updated 2023 October~1]{Warner2009}; both periods are dense wide-field survey values with $U=2$, and both LCDB diameters come from absolute magnitudes and an assumed albedo of 0.057.}
\end{deluxetable*}

\section{What LSST Can Detect} \label{sec:lsst}

An exposure of length $T$ averages the light curve: harmonic $n$ keeps the fraction
\begin{equation}
r_n=\left|{\rm sinc}\left(\frac{nT}{P}\right)\right|,\qquad {\rm sinc}(x)=\frac{\sin(\pi x)}{\pi x},
\label{eq:smear}
\end{equation}
of its amplitude. The double-peaked $n=2$ term dominates for elongated bodies. On a barrier line $r_2=|{\rm sinc}[(T/30~{\rm s})(X/D)]|$, which falls to 0.5 at $P=3.31\,T$ and to zero at $P=2T$, where only odd harmonics survive.

\begin{figure*}[t]
\centering
\includegraphics[width=\textwidth]{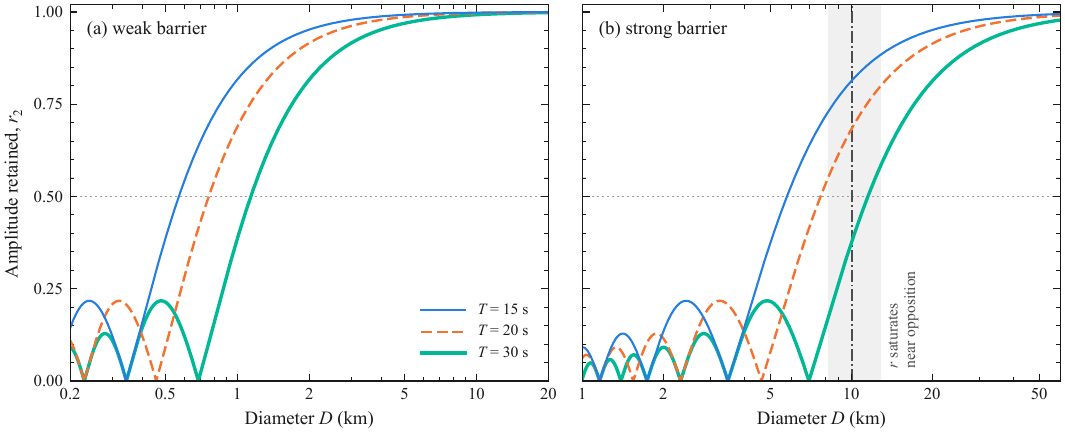}
\caption{Fraction $r_2$ of a double-peaked light-curve amplitude kept by an exposure of length $T$, for a body on the weak barrier (a) and on the strong barrier (b), from Equation~(\ref{eq:smear}) with $r_2=|{\rm sinc}[(T/30~{\rm s})(X/D)]|$. Blue solid line: $T=15$~s (two snaps); orange dashed line: $T=20$~s; thick aqua line: $T=30$~s (current LSST visits). Dotted line: $r_2=0.5$. In (b), the vertical dash-dotted line at $D=10.04$~km marks where a dark ($p_V=0.05$) asteroid at 2.5~au saturates a 30~s $r$-band image near opposition ($r=16.55$), and the gray band spans saturation levels of $r=17.00$ to 16.00 ($D=8.17$ to 12.94~km). Equation~(\ref{eq:smear}) matches a numerical average of the flux to 0.31\% for amplitudes up to 0.5~mag and $T/P\leq0.45$. Figure prepared with the help of Claude (Anthropic).}
\label{fig:smear}
\end{figure*}

LSST takes one exposure per visit, 30~s in $grizy$ and 38~s in $u$ \citep{PSTN056,PSTN057}. On the weak barrier $r_2<0.5$ only for $D<1.14$~km, so LSST can test the weak barrier above about 1~km. On the strong barrier $r_2<0.5$ for $D<11.54$~km; $r_2=0.01$ at 7~km, 0.37 at 10~km and 0.64 at 14~km (Figure~\ref{fig:smear}). Two 15~s snaps, photometered separately, would move the half-amplitude diameter on the strong barrier to 5.77~km, and the 20~s template exposures favored for Year~1 \citep{PSTN057} to 7.69~km. Snaps would cost 7\% to 9\% of the survey time \citep{PSTN056}.

At opposition, main-belt asteroids with $D=1$ to 20~km ($p_V=0.05$ to 0.25, $a=2.2$ to 3.0~au) are at least 1.82~mag brighter than the single-visit $5\sigma$ depth of $r=24.40$ (scaled from \citealt{Ivezic2019}), so brightness does not limit the test. Saturation sets the bright limit, near $r=16$ \citep{Ivezic2019}, at $r=16.55$ for 30~s in good seeing (scaled from the 15~s level of \citealt{LSSTScienceBook2009}), or at $r=17.00$, where LSSTComCam images of Rubin Data Preview~1 half-saturate \citep{Tang2026}. Near opposition, dark ($p_V=0.05$) asteroids at 2.5~au saturate in $r$ above $D=8.17$ to 12.94~km, but in $u$ and $y$ only above 32.53 and 22.78~km. On the strong barrier the $r$-band window between smearing and saturation therefore nearly closes near opposition but opens away from it and in $u$ and $y$.

A body of about 14~km or larger rotating in 2~min lies beyond the strong barrier, keeps $r_2=0.64$ in 30~s and, if dark, reaches $r=15.83$~mag at opposition at 2.5~au, brighter than the saturation level. The main belt holds 3729 bodies larger than 14~km with measured diameters in the JPL Small-Body Database and about 4050 interpolated from the size distribution of \citet[][Table~1]{Bottke2005}. None of the 2742 main-belt bodies larger than 14~km with reliable LCDB periods comes near either barrier below 100~km (ten gravity-bound bodies above 200~km lie beyond the weak line), but 30~s exposures would flatten the light curve of a minute-period body, so violators could hide among them.

On the weak barrier, about ten 30~s points detect a 0.2~mag light curve at $5\sigma$ at a known frequency for a dark body at 2.5~au with $D=1$~km, and a single point reaches that precision for $D\geq2$~km, so sampling limits the test. LSST visits a field only two or three times per night \citep{PSTN056}, so minute periods require coherent periodograms across nights or dedicated sequences of consecutive visits. A 90 day season holds about $7.52\times10^5$ independent frequencies for photometric periods of 10~s to 5~min, so a 1\% false-alarm probability needs a signal-to-noise ratio of 6.02 per object and 8.19 across the more than 5 million main-belt asteroids that LSST will observe \citep{Ivezic2019,Schwamb2023}.

\section{Searches of Rubin Data} \label{sec:dp2}

We searched DP2 \citep{RubinDP2data,RubinDP2paper}, processed with the LSST Science Pipelines \citep{RubinPipelines2026} from LSSTCam images \citep{LSSTCam2025}, using its SSObject, SSSource and DiaSource tables \citep{RubinDP2SSObject,RubinDP2SSSource,RubinDP2DiaSource}. The search covered the 12,575 DP2 asteroids with $r_H<18.9$ ($D>0.91$~km for $p_V=0.05$ and $V-r=0.18$), at least 50 observations and a usable night, and 6823 more (median $D=1.78$~km) among the other SSObjects with at least nine observations, 19,398 in all (Table~\ref{tab:dp2}). Within a night, visits were mostly 42 to 52~s apart. For each night we fit one offset per filter, a cubic trend and one sinusoid at each of 4310 trial frequencies, summed the $\chi^2$ improvements over nights without phase coherence, and converted them to a median-based score $z$. Peaks passed if $z>15$ and the smearing-corrected amplitude was at most 1.5~mag. We masked 32\% of the frequency grid, where many unrelated objects peaked, and fixed combs (Table~\ref{tab:dp2}, note b).

The search blindly recovered the published periods of five fast-rotator candidates \citep{Vavilov2026}, 2025 AG16, MN45, MG56, MV71 and MK41, and that of 491384 if its single-sinusoid period is its rotation period (Table~\ref{tab:dp2}); a targeted run missed (566130) 2017 OY62 ($z=9.2$).

Twenty-eight peaks passed both cuts. We vetted each with single-night periodograms, a clip of points more than three MADs plus three median errors from the nightly median magnitude of all filters, and 500 shuffles of the magnitudes within each night and filter. A candidate survived if the best periods of at least two nights agreed within 1\%, the second night reached $z\geq10$, and the peak kept $z>15$ at that period after clipping. Only the five published rotators above survived; the other 23, of which 20 would cross the weak barrier and 13 the strong one if their peaks traced rotation, fail (Table~\ref{tab:dp2}), five of them with a single usable night that cannot test persistence. The failures share periods: 52 of the 102 objects with $z>15$ peak at photometric periods of 11 to 13.5~s, near the fourth harmonic of the 42 to 52~s visit spacing, which unrelated asteroids cannot share. No shuffled light curve passed both cuts (0 of 800), so the artifacts are coherent in time rather than noise. Of the three peaks among the added objects, one is 2025 MK41 and two fail vetting; no candidate violator in DP2 survived.

We injected sinusoids, reduced by the 30~s smearing, into the real light curves of 1000 randomly drawn objects from each searched set and ran the full pipeline and vetting; a signal counted as recovered only if its peak passed both cuts within 1\% (at least 6 cycles per day) of the injected frequency, persisted on two nights and survived clipping. Because the injected frequencies are random and pass through the same grid, cubic trend and cuts, these recoveries include the losses from the grid spacing of 2 cycles per day and from the trend. On the weak barrier, with a rotation period twice the photometric one, recovery in the first set (median $D=2.14$~km) was 11.60\%, 18.90\% (95\% interval 16.59\% to 21.44\%) and 23.00\% for intrinsic peak-to-peak amplitudes of 0.2, 0.4 and 0.8~mag, rising with diameter from 16.51\% at 1 to 2~km to 29.76\% at 5 to 10~km for 0.4~mag. Among the added objects (median $D=1.70$~km), whose peaks mostly failed to persist, it was at most 1.00\%. On the strong barrier it was 0.40\%, 1.80\% and 2.90\% in the first set and at most 0.10\% in the second: 55.10\% of those photometric periods fall below the 10~s limit of the grid, and smearing erases most of the rest. At half the barrier period recovery fell to at most 13.60\% (weak) and 1.50\% (strong). Weighted by sample size, the DP2 completeness is 7.59\%, 12.43\% and 15.26\% on the weak barrier and 0.26\%, 1.20\% and 1.92\% on the strong. The fraction of weak-barrier violators among the 19,398 objects is therefore below $1.24\times10^{-3}$ at 95\% confidence for 0.4~mag; on the strong barrier our result is a forecast of sensitivity rather than a test.

We repeated the search on the Prompt Products Database (PPDB) of the live survey \citep{RubinPrompt2026}, whose contents are public and queryable since 2026 November~30.\footnote{\url{https://prompt-products.lsst.io/access/index.html}} As of 2026 December~17 it held 7,544,081 solar system observations from 2024 November to 2025 September, mostly DP2 visits photometered by the prompt pipeline, and 997,844 from 2025 October~25 on. We used the 7,528,132 and 938,971 linked to an SSObject; 4109 rows of the second set entered the database after we downloaded it. In the first set, 398 of 22,451 searched objects (19,033 also searched in DP2) passed both cuts, against 31 in DP2, so we added a test for systematics: a survivor was flagged if the other searched objects sharing at least 50 of its visits also peaked at its period (Table~\ref{tab:dp2}, note e). This flagged 377 survivors, and nine more shared their period with at least two other survivors; 110 of the 398 peak within 1\% of 22.03~s, near the second harmonic of the visit spacing. Of the remaining 12, five are published rotators of Table~\ref{tab:dp2}, three cross no barrier, and four would cross one but fail vetting, among them 1988 VZ1 ($D=17.72$~km). From 2025 October~25 on, 1652 objects were searchable and seven passed both cuts. Six came from one field observed on 2026 February 16 to 26, where the test flagged five; of the other two, only 2026 DP44 (0.49~km) would cross the weak barrier, and only if single-peaked. No shuffled light curve passed in either set (0 of 800 each). With the shared-visit test in the vetting (our reimplementation reproduces 391 of its 398 decisions, and four of the seven differences are survivors with fewer than ten neighbors), injections into 1000 objects of each set recovered 4.30\% to 9.10\% (DP2 period) and 16.50\% to 25.40\% (live survey) of weak-barrier signals and at most 2.70\% of strong-barrier signals.

\begin{table*}[t]
\centering
\caption{Searches of Rubin DP2 and the PPDB\label{tab:dp2}}
\scriptsize
\begin{tabular}{p{3.00in}p{3.55in}}
\hline\hline
Item & Value \\
\hline
\multicolumn{2}{l}{\textit{Sample}} \\
DP2 solar system objects (SSObject) & 299,343 \\
Selected: $r_H<18.9$ and at least 50 observations & 24,377 \\
Searched: at least one usable night$^{\rm a}$ & 12,575 (51.59\% of selected; 4.20\% of DP2) \\
Other SSObjects with at least 9 observations; searched among these$^{\rm a}$ & 194,047; 6823 (3.52\%) \\
Searched in all & 19,398 (6.48\% of DP2) \\
\hline
\multicolumn{2}{l}{\textit{Method}} \\
Photometric periods searched & 10~s to 72~min (rotation periods 20~s to 2.4~h if double-peaked) \\
Score & $z=(S-{\rm median}\,S)/(1.4826\,{\rm MAD})$, $S$ summed over nights without phase coherence$^{\rm b}$ \\
Peaks passing both cuts ($z>15$, corrected amplitude at most 1.5~mag) & 28 (first 12,575); 3 (added 6823) \\
\hline
\multicolumn{2}{l}{\textit{Vetting of the 28 survivors among the first 12,575 objects, and of the 3 among the added objects}} \\
Same period on two or more nights, robust to clipping & 5 (all published; none beyond a barrier) \\
Peak lost or moved after clipping & 10 \\
Peak on one night of two to eight usable nights; single usable night & 8; 5 \\
Objects with $z>15$ peaking at photometric periods of 11 to 13.5~s & 52 of 102 \\
Shuffled light curves passing both cuts & 0 of 800 (and 0 of 800 among the added objects) \\
Added objects: published rotator recovered; failed vetting & 1 (2025 MK41); 2 \\
\hline
\multicolumn{2}{l}{\textit{Recoveries: our rotation period (published period)$^{\rm c}$}} \\
2025 AG16; 2025 MN45 & 445.4~s (445.51~s); 112.9~s (111.60~s; 112.8~s in \citealt{Greenstreet2026}) \\
2025 MG56; 2025 MV71; 2025 MK41 (added objects) & 949.5~s (950.4~s); 771.4~s (770.4~s); 226.2~s (226.8~s) \\
(491384) 2012 BZ145 & 249.7~s or 499.4~s (250.92~s)$^{\rm d}$ \\
\hline
\multicolumn{2}{l}{\textit{PPDB, queried 2026 December 16 and 17}} \\
DP2 period, prompt photometry: searched (also in DP2); passing both cuts & 22,451 (19,033); 398 \\
\quad Flagged by shared visits; by shared period$^{\rm e}$; remaining & 377; 9; 12 (5 published, 3 no barrier, 4 fail vetting) \\
From 2025 October 25: searched; passing both cuts; flagged by shared visits$^{\rm e}$ & 1652; 7; 5 \\
\hline
\end{tabular}
\begin{minipage}{6.75in}
\vspace{3pt}
$^{\rm a}$\,Detections split at gaps longer than 0.25~d; a usable night has at least nine detections plus one per filter used that night, all with $S/N>10$ and unsaturated. Diameters of the added objects use $r_H$, or $g_H-0.45$ or $i_H+0.15$ for the 657 without $r_H$; 27 have no absolute magnitude.\par
$^{\rm b}$\,$S$ is the $\chi^2$ improvement of the sinusoid, divided by the larger of 1 and the reduced $\chi^2$; MAD is the median absolute deviation of $S$. Masked: bins where the mean $z$ of all objects exceeds its median by 5 MADs or that hold over eight times the median number of best peaks (each widened by two bins), and bins within 40 cycles per day of multiples of 720, 1000 and 1440 cycles per day.\par
$^{\rm c}$\,Rotation period taken as twice the photometric period; published periods from \citet{Vavilov2026}. The recoveries of 2025 AG16, 2025 MN45, 2025 MG56, 2025 MV71 and 2025 MK41 were blind.\par
$^{\rm d}$\,Its published period equals our photometric period; its period is not settled.\par
$^{\rm e}$\,Shared visits: objects sharing at least 50 of a survivor's visits peak at its period (median $z$ over 0.5 above that of all objects, or over 5\% above $z=5$). Shared period: two or more other survivors peak within 1\%.\par
\end{minipage}
\end{table*}

The search code and figure inputs are available on Zenodo \citep{EldadiLoeb2026code}; the frequency masks and injection results, derived from proprietary DP2 data, are available from the corresponding author to Rubin data-rights holders. DP2 is available to Rubin data-rights holders, and the PPDB through the Rubin Science Platform.

\section{Discussion} \label{sec:discussion}

A candidate violator needs its period confirmed with exposures much shorter than the period, a light curve that excludes twice that period and a binary, images free of activity, and a diameter from thermal infrared photometry or an occultation. JWST, free of the atmosphere and sensitive in the thermal infrared, could measure both the period and the diameter of a main-belt candidate more reliably than ground-based telescopes, and for $D>10$~km a spectrum, feasible in minutes \citep{McClure2026}, would add its composition.

A coherent multi-night search of the full survey, with per-visit zero points and survivors compared with the other asteroids in their visits, would tighten these limits.

If $N$ bodies are tested with completeness $\epsilon$ and none crosses a barrier, the fraction of violators is below $3/(\epsilon N)$ at 95\% confidence: $8.05\times10^{-4}/\epsilon$ to $7.41\times10^{-4}/\epsilon$ beyond the strong barrier for the 3729 to 4050 main-belt bodies larger than 14~km, and $2.21\times10^{-6}/\epsilon$ beyond the weak barrier for the $1.36\times10^6$ bodies larger than 1~km \citep{Bottke2005}. Our DP2 injections give $\epsilon=0.12$ on the weak barrier for 0.4~mag and diameters near 2~km. Above 14~km $\epsilon$ is not measured; injections into the 43 objects above 10~km in our four samples recovered 10 strong-barrier signals at 0.4~mag (95\% interval 13.15\% to 37.74\%), and smearing and saturation keep $\epsilon$ well below 1 in any survey with 30~s exposures.

A confirmed violator of the strong barrier larger than a few kilometers would require both a natural material with a higher strength-to-density ratio than iron meteorites ($S/\rho>51.28$~kJ~kg$^{-1}$) and a spin-up path other than YORP. A violator of only the weak barrier would need rock free of flaws longer than about 0.6~m and, above 12.06~km at 2.5~au, a spin-up path other than YORP.

\begin{acknowledgments}
We thank Eric Keto for sharing his calculations of YORP and collisional spin-up. This material is based upon work supported in part by the National Science Foundation through Cooperative Agreements AST-1258333 and AST-2241526 and Cooperative Support Agreements AST-1202910 and 2211468 managed by the Association of Universities for Research in Astronomy (AURA), and the Department of Energy under Contract No. DE-AC02-76SF00515 with the SLAC National Accelerator Laboratory managed by Stanford University. Additional Rubin Observatory funding comes from private donations, grants to universities, and in-kind support from LSST-DA Institutional Members. This publication is based in part on proprietary Rubin Observatory Legacy Survey of Space and Time (LSST) data, and was prepared in accordance with the Rubin Observatory data rights and access policies. All authors of this publication meet the requirements for co-authorship of proprietary LSST data. This research uses services or data provided by the Rubin Science Platform at NSF-DOE Vera C. Rubin Observatory, which is jointly funded by the U.S. National Science Foundation and the U.S. Department of Energy, Office of Science.
We used Claude (Anthropic) to help prepare the figures; the authors verified them and take responsibility for the content.
A.L. was supported in part by the Galileo Project at Harvard University. O.E. was supported in part by the Fulbright Program.
\end{acknowledgments}

\facilities{Rubin:Simonyi (LSSTCam), Rubin:USDAC}

\software{NumPy, SciPy, SymPy, Matplotlib, Astropy, pandas, PyVO}

\bibliography{references}{}
\bibliographystyle{aasjournalv7}

\end{document}